\documentclass{optica-article}

\usepackage{siunitx}
\usepackage[version=4]{mhchem}

\journal{opticajournal} 

\articletype{Research Article}

\usepackage{lineno}

\begin{document}

\title{Transfer-Printed Photonic MEMS Switch Based on Multimode Interference}

\author{Marinus C. van der Maas,\authormark{1,2,*} Jan Riegelmeyer,\authormark{1,2,3} 
Carlos Errando-Herranz,\authormark{1,2,3} and Ryoichi Ishihara\authormark{1,2}}

\address{\authormark{1}Quantum and Computer Engineering Department, Delft University of Technology, Delft, Netherlands\\
\authormark{2}QuTech, Delft University of Technology, Delft\\
\authormark{3}Kavli Institute of Nanoscience, Delft University of Technology, Delft\\}

\email{\authormark{*}m.c.vandermaas@tudelft.nl}

\begin{abstract*} 

Large-scale reconfigurable photonic integrated circuits require optical switches with low power consumption, making micro-electromechanical systems (MEMS) switches an attractive solution. 
However, MEMS fabrication can impose materials-compatibility and process-integration constraints.
Furthermore, the release of suspended MEMS structures can introduce failure mechanisms such as stiction and mechanical damage.
Hybrid integration can be used to overcome such constraints by separating the fabrication of devices over multiple substrates.
In this work, we develop a hybrid integrated optical MEMS switch that combines evanescent coupling modulation using electrostatic actuation with multimode interference.
We refer to this device as a MEMS integrated multimode interference coupling (MIMMIC) switch.
We fabricate the MIMMIC components in \ce{Si3N4} and assemble them via transfer printing.
Successful operation of 2 devices with extinction ratios up to \qty{15.5}{dB} is measured.
Finally, numerical simulations demonstrate how modifications to the MIMMIC design can significantly improve losses by increasing alignment tolerance, paving the way to large-scale integration.

\end{abstract*}

\section{Introduction}

Photonic integrated circuits (PICs) are rapidly increasing in scale and complexity, enabling complex applications across a diverse range of material platforms. 
As these systems grow, methods for dynamically reconfiguring optical circuits become increasingly important.
Optical micro-electromechanical systems (MEMS) switches are a major contributor to the miniaturization of active and reconfigurable PICs \cite{errando2019mems}, and are being developed for applications such as telecommunication \cite{quack2023integrated}, LiDAR \cite{zhang2022large} and quantum computation/communication \cite{gyger2021reconfigurable}. 
MEMS switching is particularly attractive for large-scale reconfigurable PICs due to its low optical loss and near-zero static power consumption\cite{govdeli2025integrated,quack2023integrated}, while maintaining sub-microsecond switching times\cite{seok2016large,takabayashi2021broadband}.

Monolithically integrated MEMS devices are commonly realized by removing underlying sacrificial material \cite{errando2019mems,swain2024broadband, seok2016large}.
Release of freestanding device elements typically requires a selective sacrificial etching, such as wet- or vapor-phase hydrofluoric acid etching of \ce{SiO2} \cite{plaza2023vapor}, or oxygen-plasma removal of sacrificial polymers \cite{swain2024broadband}.
Wet-release processes can introduce failure mechanisms such as stiction and mechanical damage during etching, rinsing, and drying\cite{hammond2020vapor}. 
More importantly, the release of suspended MEMS structures can impose materials-compatibility and process-integration constraints. 
In particular, release chemistry must selectively remove the sacrificial material without significantly degrading exposed optical or electrical device layers.
Components that are already integrated onto the photonic circuit may therefore require additional protection.
For example, protective masking has been employed during the fabrication of MEMS actuators in photonic circuits that incorporate SNSPDs \cite{gyger2021reconfigurable,beutel2022cryo} or similar freestanding structures with superconducting layers \cite{roos2024design}. 
Although such measures can enable the integration of otherwise incompatible components, they introduce additional fabrication steps and do not eliminate the underlying process-compatibility constraints.

Hybrid integration can overcome process-compatibility constraints by decoupling the fabrication of individual components, allowing them to be processed independently before being combined into a functional device \cite{Elshaari20}.
In the context of optical MEMS, hybrid integration has previously been used to realize intensity modulators through aligned wafer bonding \cite{veldhuis1998mechano} and optical switches through flip-chip bonding of electrodes \cite{qiao2020multifunctional, qiao2022mems}. 
However, the latter approach still required an undercut etch on the receptor chip.
Among hybrid integration techniques, transfer printing is particularly attractive, as it scales well from single manual transfers to automated, wafer scale processes \cite{Roelkens;24}.
In this method, devices to transfer are fabricated on a separate chip and released, then picked up by a polymer stamp and subsequently placed on a receptor substrate \cite{Meitl2006}. 
Within integrated photonics, transfer printing has been used for a wide range of applications such as on-chip lasers \cite{Zhang:18}, detectors \cite{Goyvaerts:20,Tao:25}, and quantum emitters \cite{Katsumi:18}. 

\begin{figure}[htbp]
\centering\includegraphics[width=0.99\textwidth]{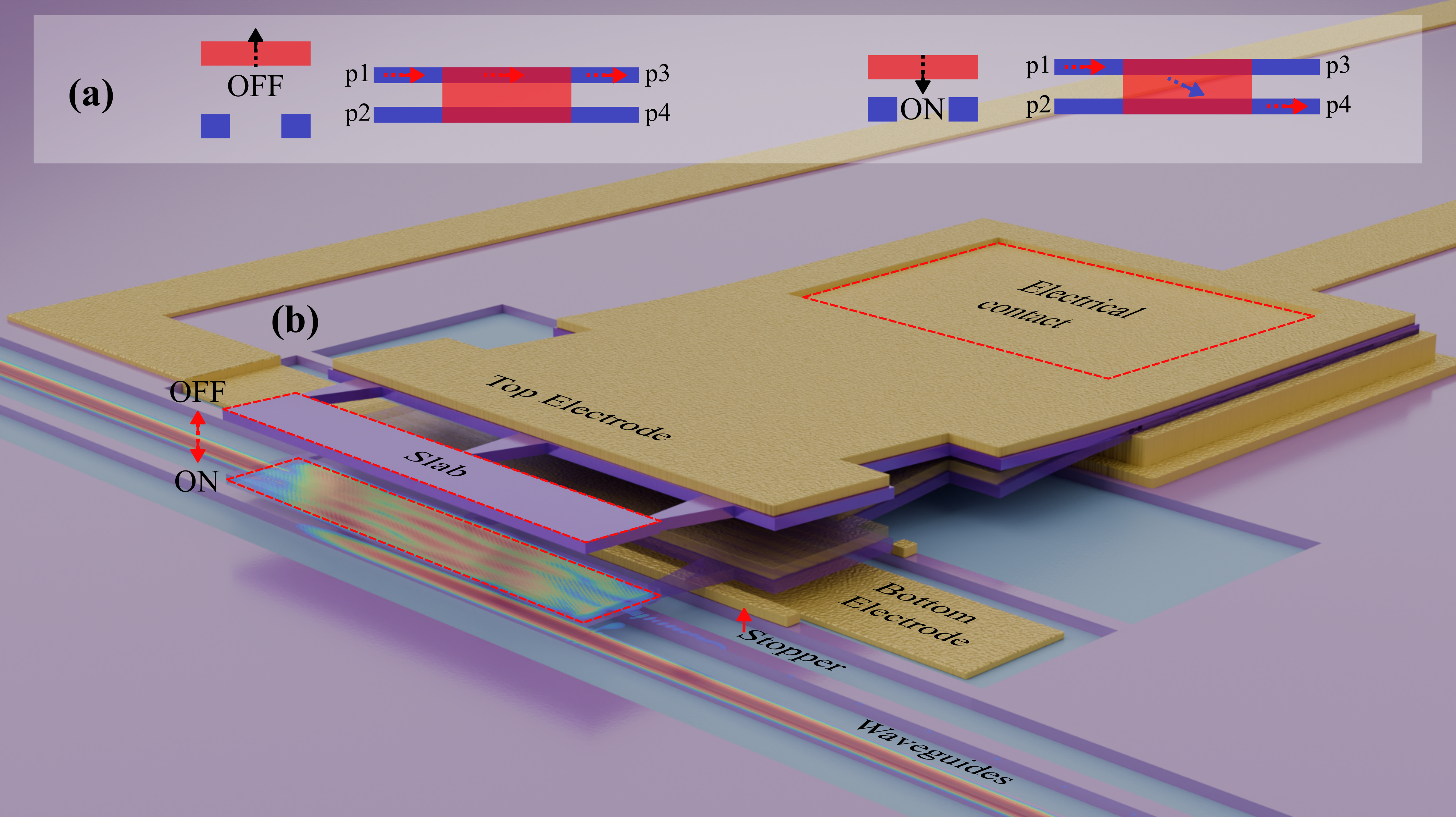}
\caption{(a) Coupling mechanisms enabling optical MEMS switching (b) Artistic illustration of a MIMIC switch and its operating principle.} 
\label{fig:Figure_1}
\end{figure}

In this work, we address process-compatibility constraints by introducing a transfer-printed MEMS switch.
The switch employs a suspended multimode interference (MMI) waveguide, transfer-printed above two fixed, parallel and single-mode waveguides.
Figure \ref{fig:Figure_1}(a) illustrates the switching concept, which we refer to as the MEMS-integrated multimode interference coupling (MIMMIC) switch. 
Electrostatic actuation modulates the vertical gap and, consequently, the evanescent coupling between the MMI waveguide and the fixed waveguides. 
Light coupled into the MMI waveguide undergoes multimode interference before coupling back into the fixed waveguides, enabling optical switching.
We fabricate, assemble and measure MIMMIC switches with MMI waveguides parallel to the fixed waveguides.
The complete MIMMIC structure is illustrated in Fig.\ref{fig:Figure_1}(b).
Finally, we numerically demonstrate how rotating the MMI waveguide relative to the fixed waveguides can improve tolerance to transfer-printing misalignment.

\section{MIMMIC switch design}

Transfer printing places a constraint on switch design that monolithic integration does not. 
In a monolithically integrated photonic switch, light can transfer from a input waveguide to an output waveguide and light can continue propagating in the output waveguide.
With multiple photonic layers, this can even be realized even for a vertically integrated switch \cite{swain2024broadband}. 
In a transfer printed architecture, on the other hand, the photonic circuit forms a single continuous layer, and the printed element is only a short, finite structure on top of it. 
Light that couples into this printed element also needs to leave it again, similar to monolithically integrated MEMS switches based on adiabatic coupling \cite{seok2016large, han202132}. 
Incorporating the input and output coupling on the transfer-printed structure makes it long, and longer suspended waveguides are inherently more flexible and fragile. 
This makes them prone to bending and misalignment during the printing and requires additional support structures. 

The MIMMIC switch addresses this constraint by employing a multimode waveguide as the transfer-printed element. 
This MMI waveguide is wider than the fixed, single-mode waveguides on the receptor chip and therefore has increased mechanical stiffness.
The MMI waveguide serves as an intermediary to transfer power between the two fixed waveguides.
When the MMI waveguide is positioned sufficiently far above the fixed waveguides (i.e. when the vertical optical gap $g_{opt}$ is large), evanescent coupling is negligible, allowing light to propagate uninterrupted trough the fixed waveguides.
Electrostatic actuation is used to reduce $g_{opt}$, enabling light from the fundamental mode of the input waveguide to couple into the supported modes of the MMI waveguide. 
Within this multimode region, interference between the excited modes enables lateral redistribution of optical power before it couples back into the fixed waveguides. 

\begin{figure}[htbp]
\centering\includegraphics[width=0.99\textwidth]{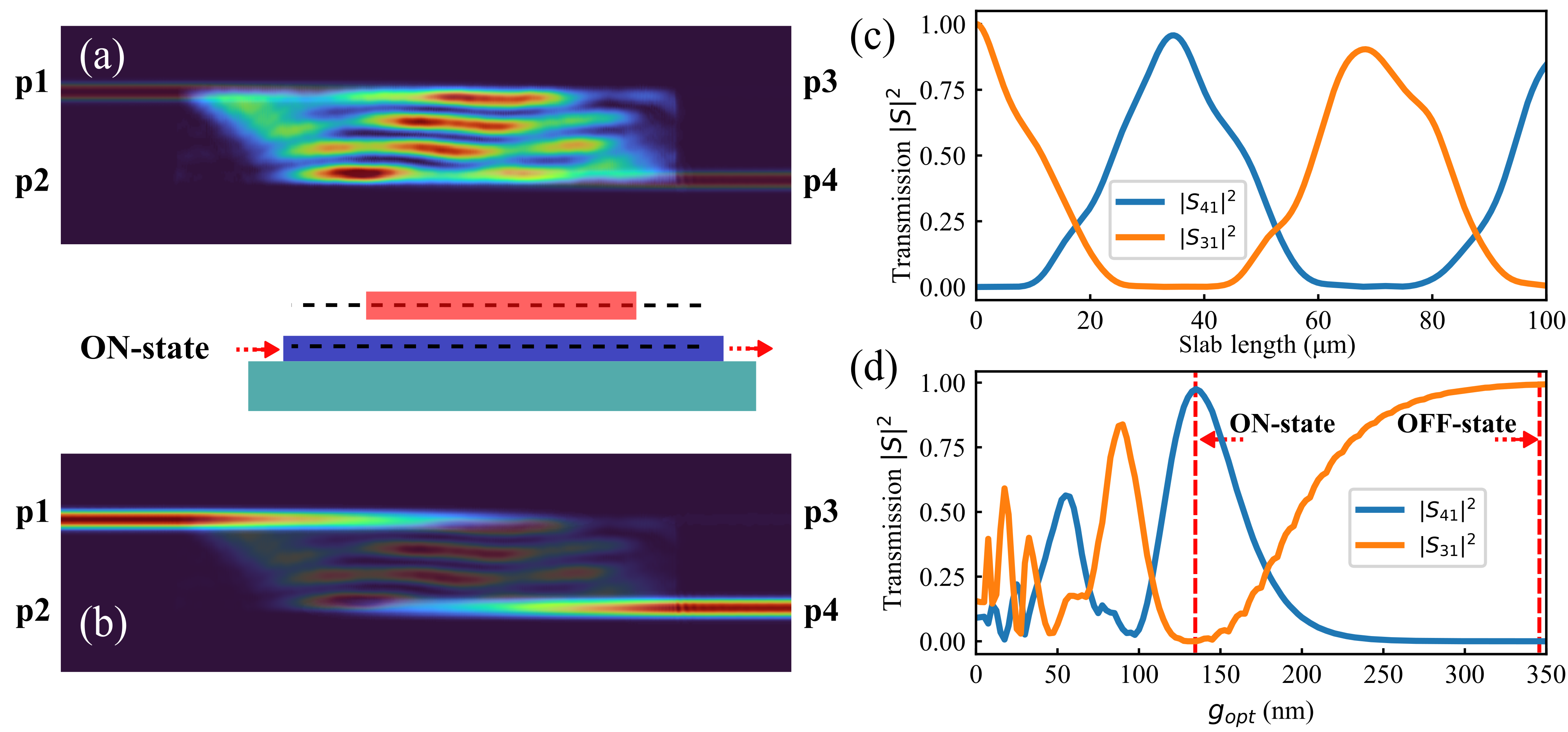}
\caption{ON-state field profiles at the cross-section of the (a) MMI waveguide and (b) fixed waveguides. (c) Transmission as a function of MMI waveguide length. (d) Simulated power transfer as as function of plate height above the substrate for the chosen device dimensions.}
\label{fig:switching_concept}
\end{figure}

In the ON-state, the MIMMIC switch is similar to a multimode interferometer (MMI), with the exception of input and output port configurations.
MMIs typically have ports that are directly connected to the wide multimode section of the device.
An input signal from such a port activates supported modes in the multimode section, which interfere and generated images along the length of the MMI \cite{soldano1995optical}.
The MIMMIC switch, on the other hand, does not have a direct physical connection to its multimode section. 
Instead, it uses evanescent coupling as a gradual input port, as shown through simulation in Fig. \ref{fig:switching_concept}(a) and (b).
Coupling occurs over a finite distance, rather than the singular location caused by the index-step in a typical MMI.

Inside the MMI waveguide, multimode interference causes self-images to appear above the drop-waveguide, which subsequently couple to it. 
Since the fixed waveguide to MMI waveguide coupling is evanescent, rather than a step-index, these self-images are extended over a longer distance.
This longer distance allows evanescent coupling between the drop- waveguide and the self-images above it.
If the MMI waveguide does not terminate at the point where all optical power is coupled back into a fixed waveguide, then this power couples back into the MMI waveguide again.
Similar to an MMI, the MIMMIC structure will therefore cause periodic self-images in both the MMI waveguide and the two fixed waveguides. 
Figure \ref{fig:switching_concept}(c) shows the transmission through both fixed waveguides as a function of MMI waveguide length. 

Switching in the MIMMIC architecture is facilitated by modulation of the evanescent coupling strength. 
Evanescent coupling strength, and with it the coupling length, depends strongly on the gap between two photonic waveguides\cite{huang1994coupled}.
The transmission characteristics of the MIMMIC switch therefore depend strongly on the vertical gap $g_{opt}$ between the fixed waveguides and the MMI waveguide above it, as shown in Fig. \ref{fig:switching_concept}(d)).
In the OFF-state, the only requirement is that $g_{opt}$ must be large enough that evanescent coupling is negligible, in order for the insertion loss in the through-waveguide to be low.
The optical gap $g_{opt,ON}$, corresponding to the ON-state, where all optical power is coupled into the drop-waveguide, is determined by the waveguide dimensions and the MMI waveguide dimensions.

\begin{figure}[htbp]
\centering\includegraphics[width=0.49\textwidth]{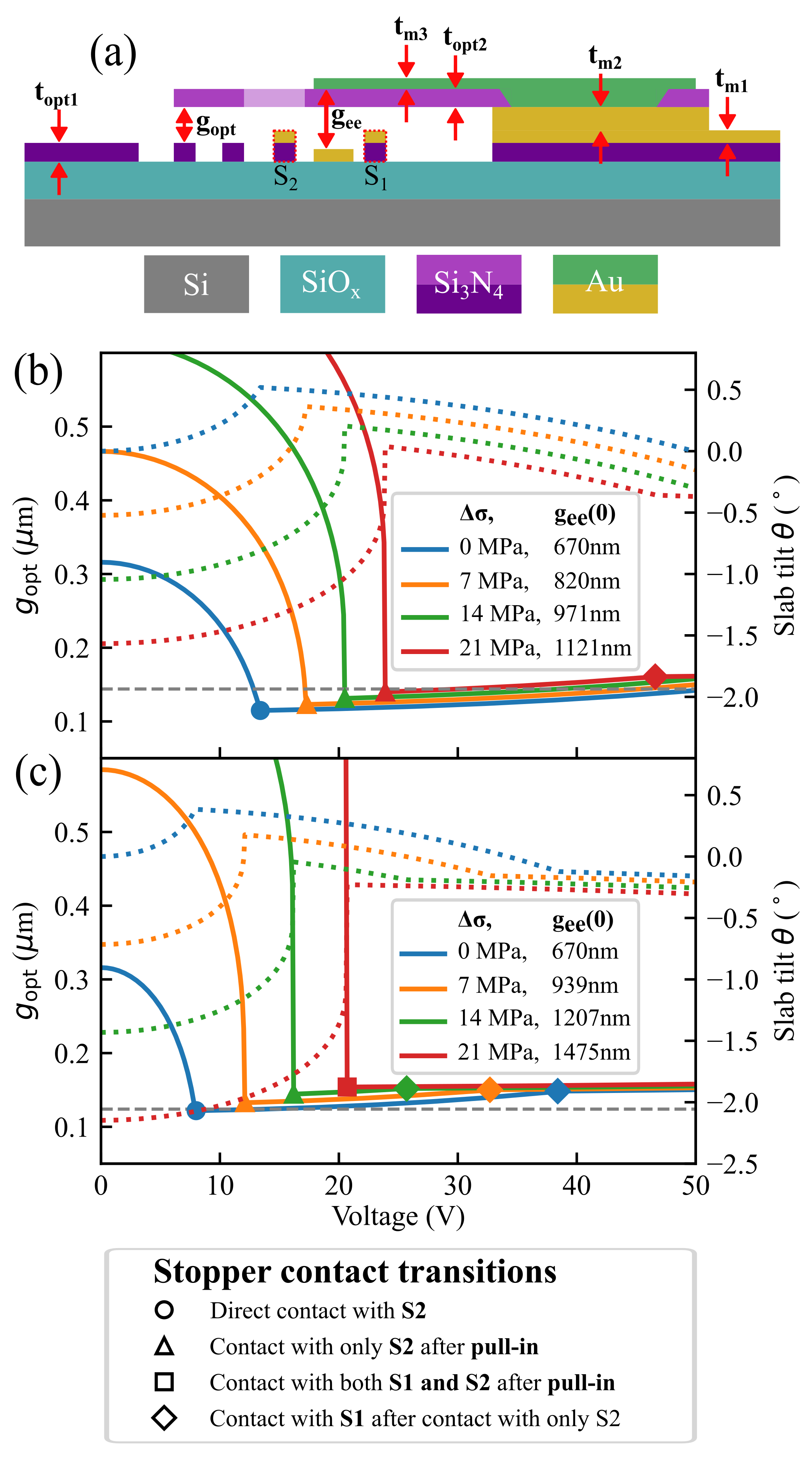}
\caption{(a) Layer stack of the transfer printed device. (b) Simulated actuation height and MMI waveguide tilt as a function of the applied potential of the \qty{30}{\micro\meter} cantilever, and (c) the \qty{40}{\micro\meter} cantilever. Solid lines denote $g_{opt}$ while dotted lines represent the MMI waveguide tilt. The horizontal gray dashed line corresponds to the expected ON-state gap $g_{opt,ON}$.}
\label{fig:Figure_cantilever}
\end{figure}

The MMI waveguide actuation in the MIMMIC switch is facilitated by a parallel plate capacitance, as shown in Fig. \ref{fig:Figure_cantilever}(a).
One electrode is fabricated directly on the receptor oxide layer, while the other electrode is fabricated on top of the cantilever as part of the transfer-printed chiplet.
Electrical contact between electrical leads on the receptor substrate and electrodes on the cantilever chiplets is facilitated by vertical Au-Au diffusion bonding. 
This is achieved by etching an opening in the chiplet optical layer before depositing the top Au layer and pressing the chiplet and receptor Au layers together during transfer printing.
The optical gap $g_{opt}$ when no voltage is applied over the electrodes is determined by the thickness of the metal layers on the receptor (i.e. $g_{opt}(0)=t_{m1}+t_{m2}$).
The corresponding gap between the electrodes is also determined by the thickness of the optical layers (i.e. $g_{ee}(0)=t_{opt1}+t_{m2}+t_{opt2}$).

For a parallel-plate capacitance, the large displacement required to switch between the OFF- and ON-states (Fig. \ref{fig:switching_concept}(d)) imposes a stringent constraint on the initial actuation gap. 
For an ideal parallel-plate electrostatic actuator, the maximum stable displacement is limited to one-third of the zero-voltage gap before pull-in occurs \cite{hung1999extending}. 
Consequently, the initial gap $g_{ee}(0)$ must be sufficiently large to accommodate the required switching displacement, while remaining small enough to keep the ON-state actuation voltage below the pull-in voltage.

Additionally, considering the small ON-state operating height range, actuation voltage fluctuations can increase the insertion loss or, in the worst case, cause a pull-in event.
Another complicating factor is the residual stress mismatch $\Delta \sigma$ between the \ce{Si3N4} and \ce{Au} layers, which causes the cantilever to bend upwards.
As a result of this, $g_{opt}(0)$ is in practice always larger than the sum of $t_{m1}$ and $t_{m2}$.
One could account for this increase in $g_{opt}(0)$ by decreasing the thickness of layer m1 or m2.
However, this would rely on the assumption that the $\Delta \sigma$ is identical for each cantilever.
Scanning electron microscope (SEM) imaging shows that this assumption is not valid.
The variation in $g_{opt}(0)$ between devices is significant, in the order of hundreds of nanometers.

For these reasons, we limit the actuation range of the cantilever by adding stopper structures (see Fig. \ref{fig:Figure_cantilever}(a)). 
We added two stoppers to the structure, which are designated S1  and S2.
They are located on both sides of the bottom electrode.
Figure \ref{fig:Figure_cantilever}(b) and (c) show the simulated actuation gap as a function of voltage for spring lengths of \qty{30}{\micro\meter} and \qty{40}{\micro\meter} respectively.  

The addition of stoppers effectively decreases the sensitivity of the actuation height on the voltage around $g_{opt,ON}$.
Contact between the cantilever and the stoppers can happen in one of several ways.
If $g_{opt}(0)$ is small (small $\Delta \sigma$), the cantilever will make contact with S2 before a pull-in event can take place.
In this case, the $g_{opt}$ will decrease below $g_{opt,ON}$ as voltage is increased.
A further increase in voltage will cause $g_{opt}$ to increase again, until the cantilever touches both S1 and S2.
On the other hand, if $\Delta \sigma$ is large, then $g_{opt}(0)$ is large.
This will cause the cantilever to collapse onto S2 by means of a pull-in event, rather than direct contact.
If the $g_{opt}(0)$ is large enough, pull-in will cause the cantilever to collapse on both S1 and S2.

The stoppers also affect the MMI waveguide tilt, as shown in Figs. \ref{fig:Figure_cantilever} (a) and (b).
Since the cantilever is single-side clamped, any deflection effectively tilts the MMI waveguide, which results in $g_{opt}$ not being identical for the two fixed waveguides.
When the cantilever contacts S2, a further increase in actuation voltage not only causes $g_{opt}$ to increase, but it also reduces the tilt introduced by downward deflection.
Additionally, they prevent the structure from full collapse, where the atomically smooth surfaces of the fixed waveguides come in contact with the bottom surface of the MMI waveguide.
In such case, the stiction forces are larger than the cantilever spring force and the cantilever no longer resets.
This is not only relevant during actuation, but also during transfer printing, where the push-down forces of the stamp bend the cantilever downward.

\section{Fabrication}

\begin{figure}[htbp]
\centering\includegraphics[width=0.99\textwidth]{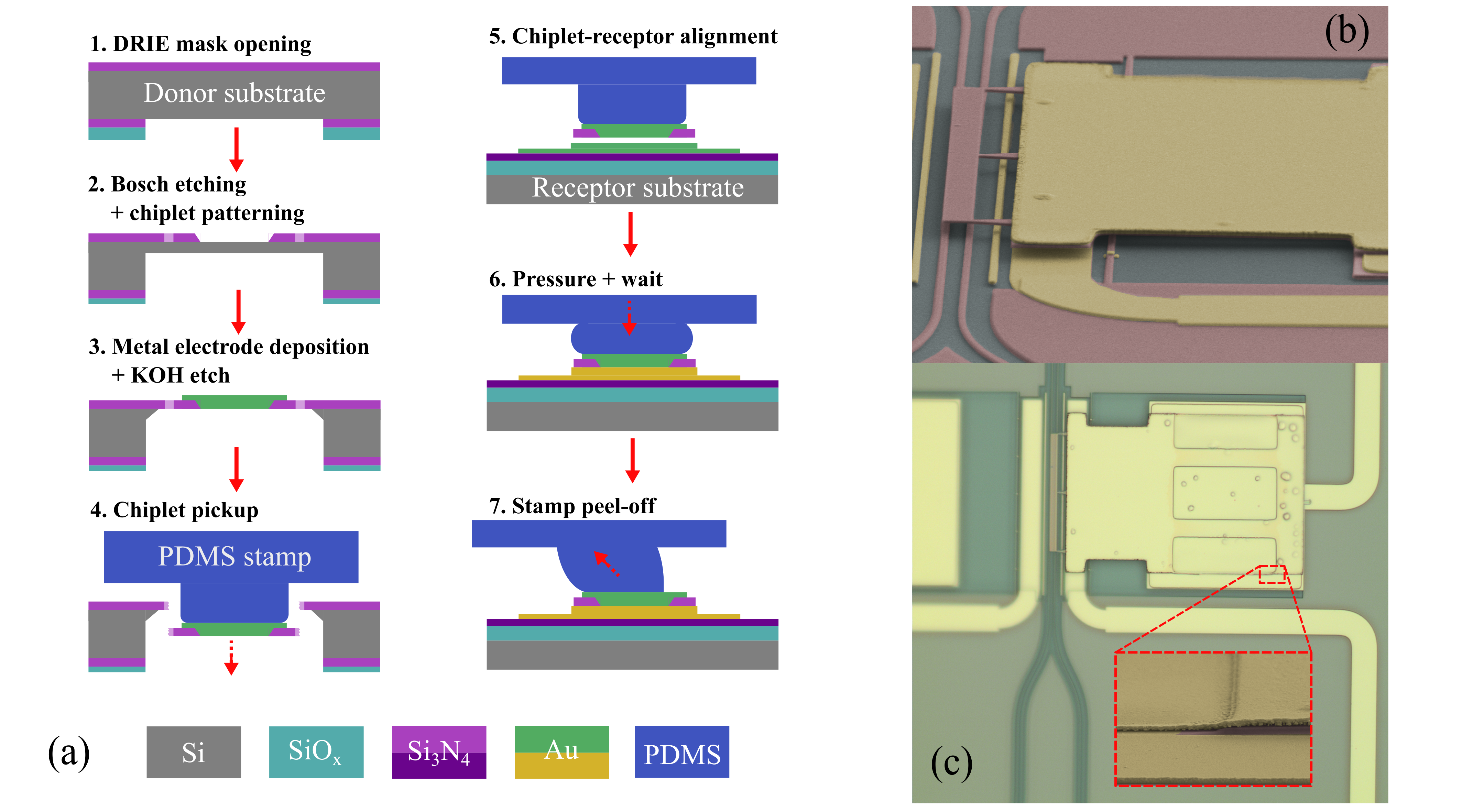}
\caption{(a) Chiplet fabrication and integration process. (b) False colored SEM image of a MIMIC switch cantilever. (c) Optical microscope image of a MIMIC switch after transfer printing. The inset shows a false-colored SEM image of the Au-Au interface of receptor and chiplet.}
\label{fig:Figure_fabrication}
\end{figure}

The MIMMIC switches were realized by transferring separately fabricated cantilever chiplets from a donor substrate to a receptor chip via transfer printing.
Chiplet fabrication was achieved by releasing optical structures on the front-side of a silicon donor substrate using both wet and dry through-wafer etching from the backside of the substrate. 
The chiplet fabrication process is shown in \ref{fig:Figure_fabrication}(a).

First, a \qty{250}{nm} Low-Pressure Chemical Vapor Deposition (LPCVD) \ce{Si3N4} layer was deposited on the \qty{300}{\micro\meter} thick double-side polished Si substrate. 
Then, a \qty{3}{\micro\meter} \ce{SiO2} etch mask was deposited on the backside using Plasma Enhanced Chemical Vapor Deposition (PECVD). 

Patterning of the chiplets was done on the topside of the substrate. 
Electrostatic actuation requires electrical contact from the electrodes on the chiplets to the electrical interconnect on the receptor chip. 
For this purpose, holes were etched into the top \ce{Si3N4} layer of the chiplets, which were patterned using photolithography. 
Similarly, the electrodes on the chiplets were made using photolithography---exposing the previously etched holes in the \ce{Si3N4}---and subsequent evaporation of a \qty{5}{nm} \ce{Cr} adhesion layer and a \qty{150}{nm} thick \ce{Au} layer. 
This way, electrical contact was achieved directly by placement contact of the chiplet on the placement pads.

The final step in the fabrication process is the release of the chiplets, which is achieved using a combination of Deep Reactive Ion Etching (DRIE) and KOH etching.
To achieve a small chiplet footprint on the donor substrate, the best result that can be achieved is by etching rectangular through-substrate holes from the backside, which are no larger than the size of the cantilever chiplets.
However, the lack of a stopping layer for DRIE etching on the substrate topside makes it challenging to release the chiplets this way.
The disadvantage of etching trough the full substrate with KOH only, on the other hand, is the inward angle of \SI{54.75}{\degree} that KOH etches in the <100> oriented substrate. 
Because of this angle, the opening on the donor substrate backside must be significantly larger than the chiplet footprint on the frontside. 
By using a combination of RIE to etch partially through the substrate and KOH etching to remove the remaining substrate, this footprint increase was mitigated.

Rectangular holes with a width of varying dimensions were patterned in photoresist on the backside and aligned to rows of chiplets on the topside using an ASML PAS5500/80 wafer stepper. 
These patterns were translated into the substrate using a Rapier Omega i2L DRIE etcher. 
The etch depth varied between \qty{230}{\micro\meter} and \qty{250}{nm} depending on the mask size (see supplementary). 
The remainder of the substrate was etched using \qty{40}{\%} KOH at \SI{65}{\degree C} for \qty{2}{hours}. 
IPA is added as a surfactant to the KOH solution to prevent etch rate differences\cite{shin2019fabrication} and chiplet breakage during etching. 

The receptor chip was fabricated as follows: \qty{2}{\micro\meter} \ce{SiO2} was deposited on a \ce{Si} substrate via wet oxidation, followed by \qty{250}{nm} LPCVD \ce{Si3N4} deposition. 
Patterning of the optical structures and the \ce{Au} electrodes (layer m1) was performed using electron beam lithography, while optical lithography was used for patterning of the elevated electrodes (layer m2) on which the chiplets are transfer printed. 

\section{Transfer printing}

The devices were assembled by transfer printing the chiplets onto the receptor chip with the steps shown in Fig. \ref{fig:Figure_fabrication}(a).
\begin{enumerate}
    \item A polydimethylsiloxane (PDMS) stamp is positioned above the part of the chiplet where the \ce{Au} layer penetrates the \ce{Si3N4}. \item The stamp is moved downwards, sticking to the chiplet and pushing it into the opening created by the trough-wafer etching. 
    \item Adhesion of chiplet to the placement pad on the receptor was achieved by cold diffusion bonding of the Au layers. 
    The chiplets were pressed down onto the receptor by the PDMS stamp for a time $t_t$ approximately one hour.
    \item After bonding, the chiplet-to-receptor adhesion is stronger than the chiplet-to-stamp adhesion, allowing the stamp to be peeled off.
\end{enumerate}

Release of the stamp from the chiplet was consistently found to be possible after $t_p=$\qty{15}{m}.
Electrical contact resistance of the chiplets to the receptor was characterized with 4-probe measurements on dedicated receptor structures.
The contact resistance of the structures was found to be lower than \qty{0.55}{\Omega}, demonstrating good electrical bonding.
Figure \ref{fig:Figure_fabrication}(b) and (c) show SEM and microscope device images respectively.
The inset in Fig. \ref{fig:Figure_fabrication} shows the contact between the gold layers from the receptor and chiplet.

\section{Alignment accuracy}

As the devices are assembled via transfer printing, good alignment accuracy between the MMI waveguide and the fixed waveguides is required to ensure low insertion losses.
Alignment accuracy is mainly limited by the stamp translation stage resolution and the quality of the visual feedback.
Visual feedback, in turn, is limited by the alignment elements on the cantilever chiplets, which can be smaller than visible wavelengths.
Transfer printing misalignment affects the mode coupling strength between fixed waveguides and MMI waveguides.
It also affects which MMI waveguide modes couple to the fundamental waveguide mode.
It is therefore important to determine the maximum allowed misalignment.
Here we analyze the effects of lateral MMI waveguide misalignment (i.e. a shift away from the center line between the fixed waveguides) and rotational MMI waveguide misalignment.

\begin{figure}[htbp]
\centering\includegraphics[width=0.49\textwidth]{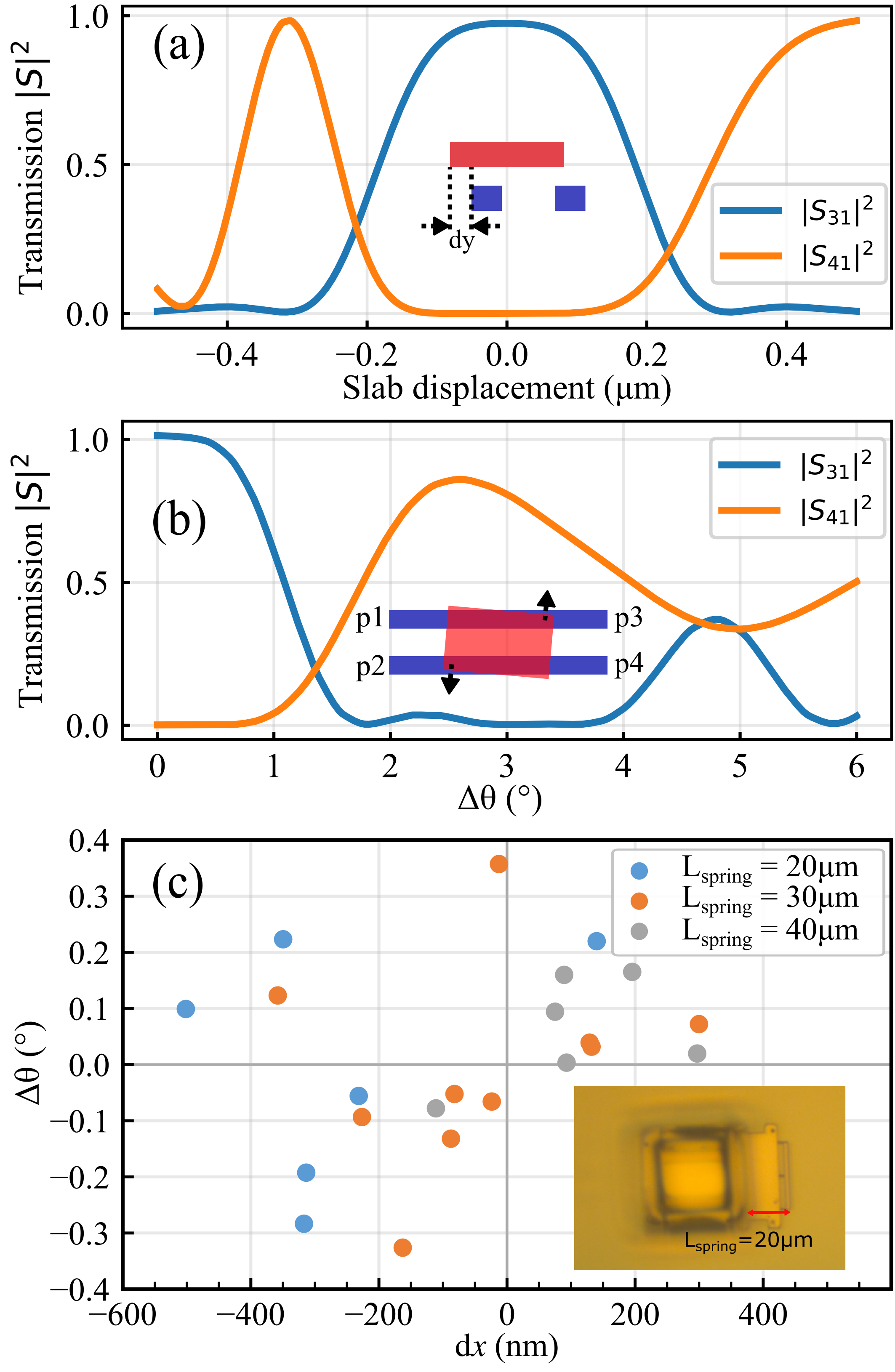}
\caption{Simulated transmission parameters at when the gap $g_{opt}=g_{opt}$ as a function of (a) the chiplet misplacement $dy$ and (b) the rotational misalignment. (c) shows the $dy$ and rotational misalignment, as measured with scanning electron microscopy. the inset shows a microscope image of a cantilever chiplet attached to the PDMS stamp. The shape of the PDMS stamp distorts the image of the chiplet.}
\label{fig:Figure_misalignment}
\end{figure}

Figure \ref{fig:Figure_misalignment}(a) shows the simulated transmission parameters as a function of the lateral MMI waveguide misalignment $\Delta x$ when the switch is in the ON-state.
A positive misalignment here represents a lateral shift in the direction of the drop-waveguide.
When $\Delta x$ has a positive and large value, coupling of the through-waveguide to the MMI waveguide is weak and most power is transmitted without interruption.
When $\Delta x$ is negative, on the other hand, the through-waveguide couples to other modes in the MMI waveguide.
At $\Delta _x \approx$ \qty{-0.31}{\micro\meter} value, this causes all power to be coupled into the MMI waveguide and back into the through-waveguide.
Assuming that the maximum allowed lateral misalignment $\Delta x_{max}$ is the misalignment where $|S_{41}|^2 = 0.95\times|S_{41}|^2_{\Delta x=0}$, then $\Delta x_{max}$ is approximately \qty{100}{\nano\meter}.

Figure \ref{fig:Figure_misalignment}(b) shows the simulated transmission parameters as a function of the rotational misalignment $\Delta \theta$ when the switch is in the ON-state.
Rotational misalignment causes changes in the coupling mechanism.
When rotated, the fixed waveguide mode couples to different MMI waveguide modes depending on the position along the length of the MMI waveguide.
Effectively, this means the ports to the MMI section are now not only gradual, but they are also position-dependent.
This shift in port position is greatest at the start and at the termination of the MMI waveguide, whereas it is small around the middle.
The maximum allowed $\Delta \theta$ is approximately \qty{0.5}{\degree}.

Around $\Delta \theta \approx$ \qty{4.8}{\degree}, there is a second peak in the transmission to the drop-waveguide. 
This implies that altered coupling mechanism can still cause a multimode interference pattern that produces clear self-images that couple to the drop-waveguide.
This is important, because, when placed at an angle, lateral misalignment between MMI waveguide and fixed waveguides does not change the geometry, effectively allowing for much larger lateral misalignment.
We explore this idea in more detail later.

Figure \ref{fig:Figure_misalignment}(c) shows the measured misalignment after transfer printing. 
We transfer printed cantilevers with three different spring lengths: \qty{20}{\micro\meter}, \qty{30}{\micro\meter} and \qty{40}{\micro\meter}.
Rotational misalignment was within the aforementioned tolerance, with a standard deviation of \qty{0.16}{\degree}.
The lateral misalignment seems to correlate to the spring length, with the shorter spring lengths having a larger misalignment. 
The reason for this is likely due to the microscope light distortion caused by the PDMS stamp (see inset of \ref{fig:Figure_misalignment}(c)).
With a shorter spring length, the MMI waveguide section of the chiplet is closer to the stamp and is therefore harder to align to the fixed waveguides.

\section{Results}

\begin{figure}[htbp]
\centering\includegraphics[width=0.99\textwidth]{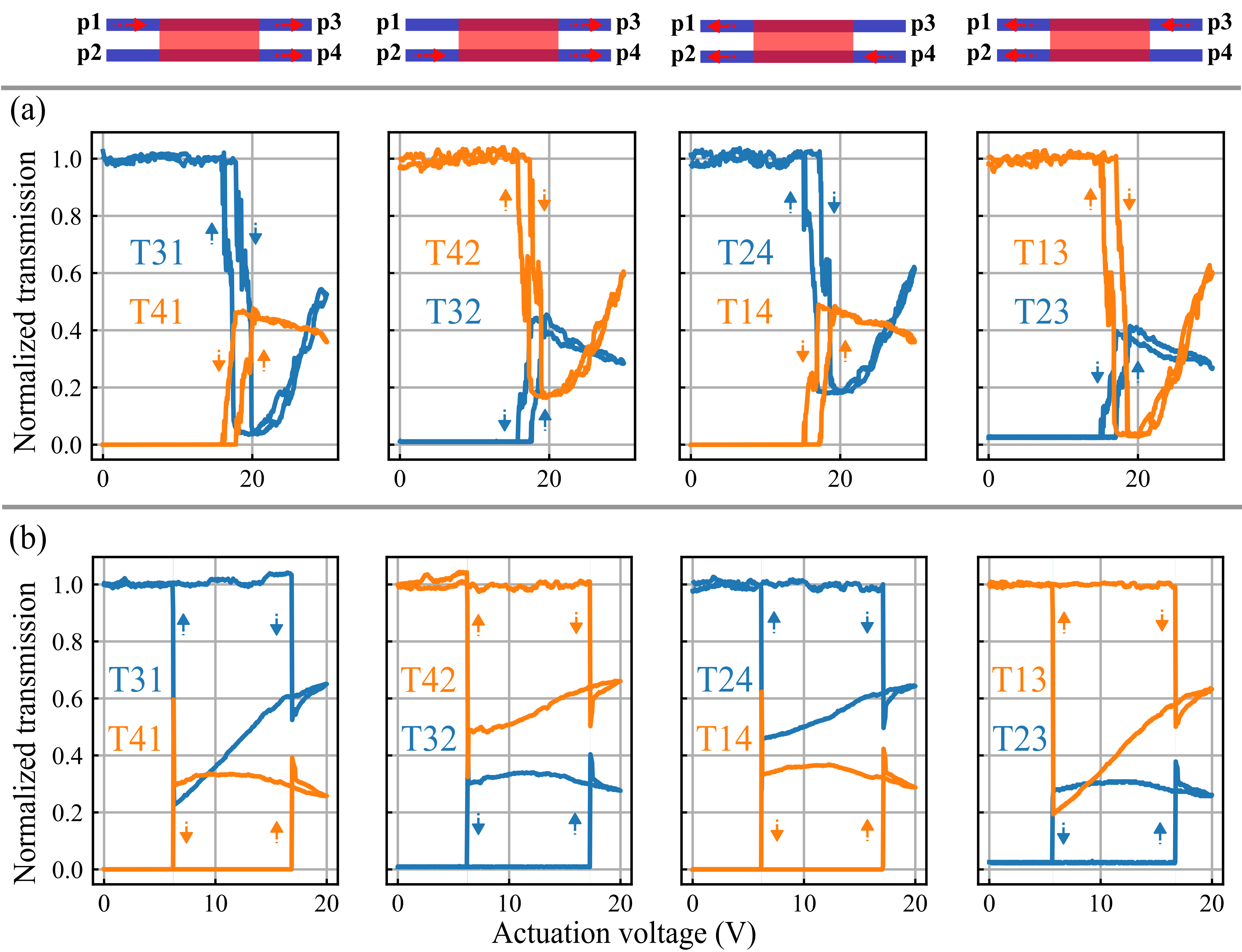}
\caption{Transmission measurement results of (a) device d1 and (b) device d2}
\label{fig:Figure_results}
\end{figure}

The transfer printed devices were measured in an optical probe station. 
\qty{633}{\nano\meter} light was generated by a laser diode.
Optical connections to the chip were facilitated by a fiber array and grating couplers.
The light was inserted in one of the four optical ports and the transmission to the two ports opposite the input port was recorded.
The electrode actuation voltage $V_{act}$ was first increased slowly, and it was subsequently decreased back to zero. 
Figure \ref{fig:Figure_results} shows the measured transmission parameters for two devices with spring lengths of \qty{30}{\micro\meter} (device d1, Fig. \ref{fig:Figure_results}(a)) and \qty{40}{\micro\meter} (device d2, Fig. \ref{fig:Figure_results}(b)) as a function of $V_{act}$. 
The panels, from left to right, correspond to different measurements configurations (i.e. input and output port arrangements).
Table \ref{tab:table_device_params} shows the dimensions, misalignment parameters and measured transmission parameters of the two devices.

\begin{table}[htbp]
\centering
\caption{Device parameters. The spring length $L_{spr}$ and the MMI waveguide length $L_{MMI}$ are design parameters. The misalignment parameters $\Delta x$ and $\Delta \theta$ are derived from SEM measurements. The optical gap $g_{opt,ON}$ that defines the ON-state is simulated. The insertion loss (IL) and extinction ratio (ER) are the lowest and highest values from the optical measurements respectively.}
\resizebox{\linewidth}{!}{%
\begin{tabular}{llllllll}
\hline
 device & $L_{spr}$ [\qty{}{\micro\meter}] 
 & $L_{MMI}$ [\qty{}{\micro\meter}] 
 & $\Delta x$ [\qty{}{\micro\meter}] 
 & $\Delta \theta$ [\qty{}{\degree}] 
 & $g_{opt,ON}$ [\qty{}{\micro\meter}] 
 & IL [dB] & ER [dB]\\
\hline
 d1 & 30 & 38 & ~25 & 0.06 & 0.145 & 3.1 & 15.5 \\
 d2 & 40 & 32 & ~110 & 0.08 & 0.125 & 2.1 & 7.1 \\
\hline
\end{tabular}%
}
\label{tab:table_device_params}
\end{table}

We define a voltage $V_{SC}$ as the actuation voltage at which the cantilever first contacts the stoppers while $V_{act}$ is being increased, regardless of the mechanism through which this contact occurs (pull-in or direct contact).
At $V_{act}=V_{SC}$, the optical gap $g_{opt}$ has reached its smallest value.
Any further increase in $V_{act}$ can only increase this gap.
If this further increase in $V_{act}$ shows an increase in drop-waveguide transmission, then this indicates that $g_{opt}\leq g_{opt,ON}$.
If, on the other hand, there is an decrease in drop-waveguide transmission, then $g_{opt}\geq g_{opt,ON}$.

For both device d1 and d2 we observe a decrease in drop-waveguide transmission while increasing $V_{act}$ and after it reaches its peak value.
This indicates that $g_{opt}\geq g_{opt,ON}$ for both devices.
For device d2 this result corresponds to the simulations in Fig. \ref{fig:Figure_cantilever}.
However, for device d1, it indicates that the $g_{opt}$ may be slightly larger than expected.
This could be caused by the stress gradient being larger than expected.
Alternatively, it could be due to the stopper height being larger than expected.

With $g_{opt}\geq g_{opt,ON}$ for both devices, $V_{SC}$ can be identified as the actuation voltage at which the drop-waveguide transmission reaches its highest value when \emph{increasing} $V_{act}$.
We observe that $V_{SC}$ for device d2 is smaller than that of device d1.
This is not unexpected, as d2 has a longer spring length. 
Additionally, we observe that the step in normalized waveguide transmission for device d2 appear to be a step-function, while for d1 this transition is more gradual.
Similar to the $V_{SC}$ value, this observation may be explained by the difference in spring length.
Stress gradients will cause a larger zero-voltage electrode gap $g_{ee}(0)$ for a larger spring length.
As a result, the gap at which pull-in occurs ($g_{opt}(V_{PI})$) is larger and the cantilever is therefor more likely to contact the stopper through a pull-in event.

Decreasing $V_{act}$ after increasing it to above $V_{SC}$ first results in a decrease in $g_{opt}$, after which it releases from the stoppers.
$V_{reset}$ is the voltage at which the cantilever is fully released from the stoppers.
$V_{reset}$ can be identified as the actuation voltage at which the through-waveguide transmission reaches its lowest value, and the drop-waveguide transmission steeply decreases when \emph{decreasing} $V_{act}$.
We observe that the relative difference between $V_{SC}$ and $V_{reset}$ is larger for device d2 than it is for device d1.
This is likely due to the difference in stopper contact mechanism.
Since the cantilever of device d2 makes contact with the stoppers via pull-in, the $V_{act}$ will exceed the pull-in voltage $V_{pullin}$ even when $V_{act}<V_{SC}$, because the gap is now much smaller than the pull-in gap.
Since this is not the case for device d1, the only additional forces this cantilever has to overcome are adhesion forces between cantilever and stoppers.

Decreasing $V_{act}$ on device d2 between $V_{SC}$ and $V_{reset}$ results in a decrease in through-waveguide transmission.
Simultaneously, it leads to an increase in drop-waveguide transmission first and then a decrease.
The decrease in through-waveguide transmission indicates that $g_{opt}>g_{opt,ON}$ over the full actuation range between $V_{SC}$ and $V_{reset}$.
The peak in drop-waveguide transmission, however, is not replicated in simulations and the origin of this is therefore unexplained.
Do note however, that at $V_{reset}$, a drop in trough-waveguide transmission and a peak in drop-waveguide transmission are visible.
This indicates that the MMI waveguide height does travel through is optimal operating height while resetting from pull-in.

We observe that the transmission parameters are not identical for all port configuration.
By comparing the first and fourth panels in Fig. \ref{fig:Figure_results} to the second and third panels, we observe that the transmission of both devices is asymmetric with respect to which waveguide is the through-waveguide. 
If the top waveguide is the through-waveguide, the trough-waveguide transmission is lower around the ON-state height than when the fixed waveguide is the through-waveguide.
Similarly, the drop-waveguide transmission also peaks higher when the top waveguide is the trough-waveguide.
This indicates an asymmetry in geometry or actuation movement along the middle-point of the two fixed waveguides.
These asymmetries can include MMI waveguide lateral and rotation misalignment, tilt and the tether connections to the spring.

\begin{figure}[htbp]
\centering\includegraphics[width=0.49\textwidth]{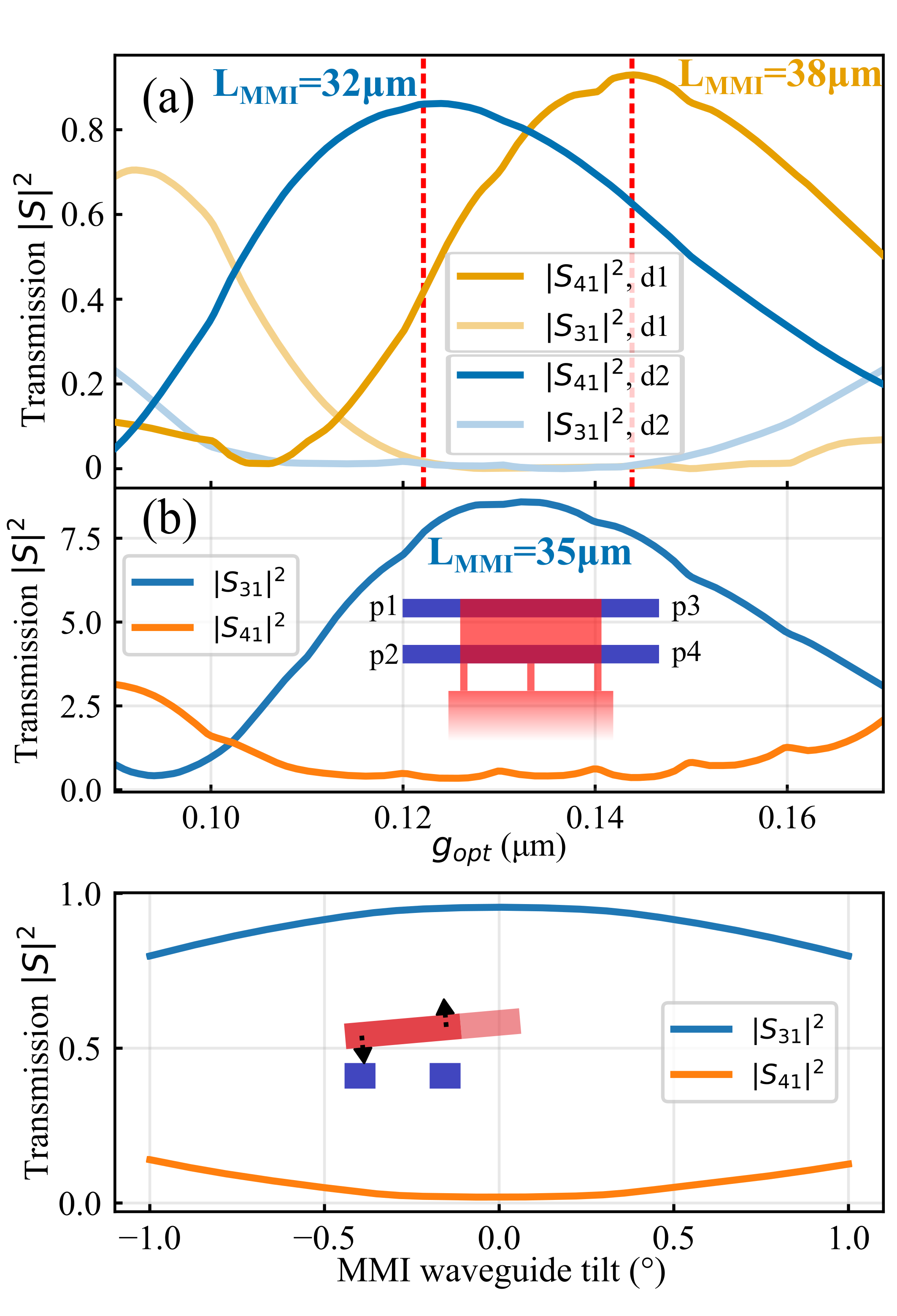}
\caption{(a) Transmission simulation of MIMMIC structures d1 (yellow) and d2 (blue) as a function of height. This simulation also takes into account the misalignment found with SEM inspection. (b) Simulated transmission as a function of the MMI waveguide tilt when $g_{opt}=g_{opt,ON}$.}
\label{fig:Figure_validation}
\end{figure}

We performed simulations to study the effect of MMI waveguide length, tilt and tethers on the transmission parameters.
Figure \ref{fig:Figure_validation}(a) shows transmission simulations of the two measured devices as a function of height, taking into account the individual dimensions and misalignment parameters. 
The expected ON-state optical gap $g_{opt,ON}$ of device d1 is larger than that of device d2. 
The reason for this is that the two devices have a different MMI waveguide length $L_{MMI}$,
A smaller gap increases the evanescent coupling, which decreases the length range over which the power is coupled into the MMI waveguide.
The self-images are therefore also contained in a smaller length range, making the optimal $L_{MMI}$ shorter.

Transmission is also affected by the tethers that attach the MMI waveguide to the cantilever, (Fig. \ref{fig:Figure_validation}(b)), as well as its tilt ((Fig. \ref{fig:Figure_validation}(c)), caused by the cantilever being single-side clamped.
Note that $L_{MMI}= $ \qty{35}{\micro\meter} in these simulations.
Both MMI waveguide tilt and the presence of tethers increase insertion loss in the ON-state and simultaneously decrease the extinction ratio.

\section{Rotated MMI waveguide}

\begin{figure}[htbp]
\centering\includegraphics[width=0.49\textwidth]{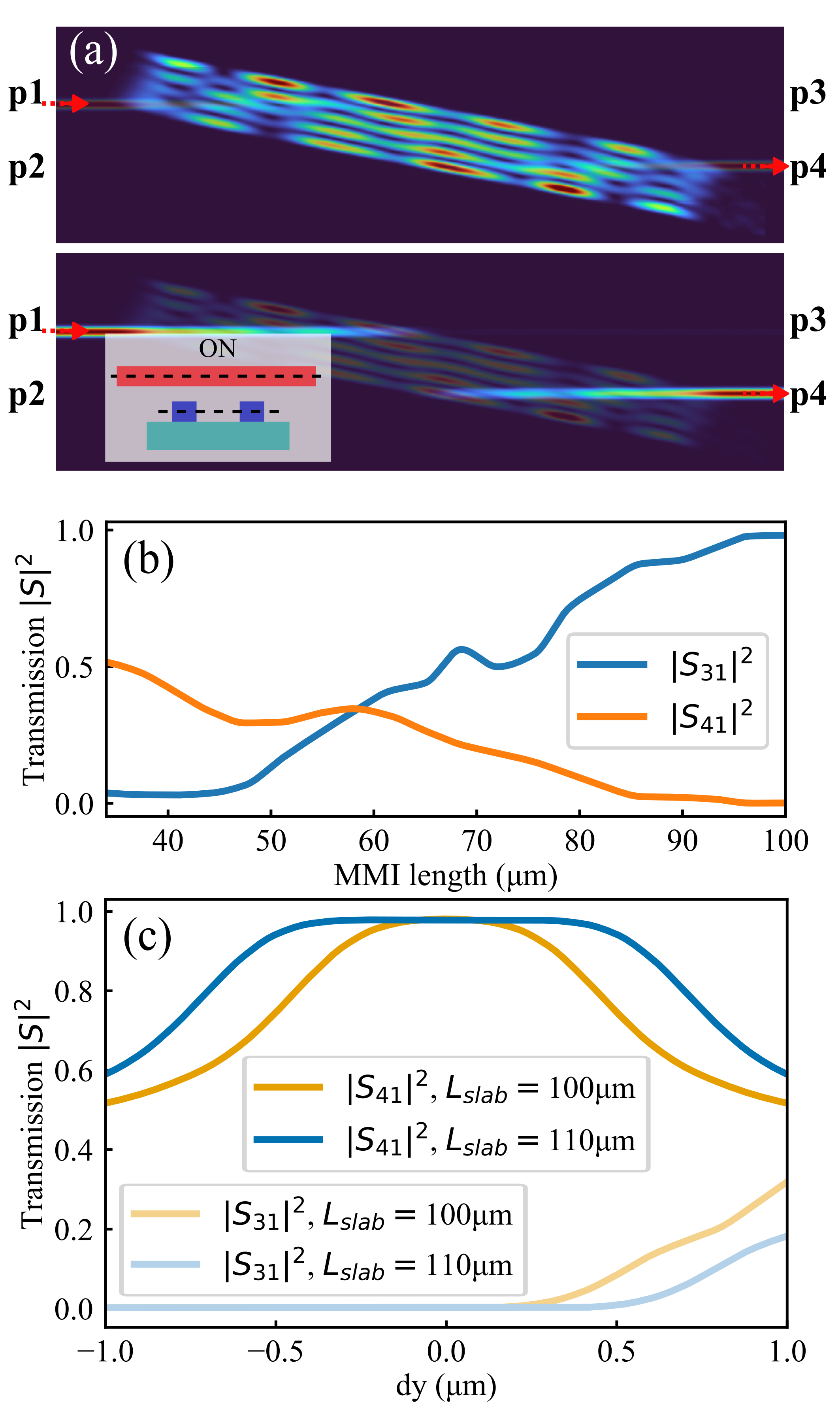}
\caption{Simulation of a MIMMIC switch with rotated MMI waveguide. (a) Top-view field profiles in the MMI waveguide (top) and fixed waveguides (bottom). (b) Transmission as a function of MMI waveguide length. (c) Transmission as a function of lateral misalignment for two different MMI waveguide lengths.}
\label{fig:Figure_angled}
\end{figure}

As was shown in Fig. \ref{fig:Figure_misalignment}, lateral misalignment is still a bottleneck towards reliable integration. 
For this reason, it is necessary to explore further optimizations that either improve alignment accuracy or improve alignment tolerance.
Solutions such as stamp size reduction, using longer spring lengths or improving alignment marker design can all contribute to improved alignment accuracy.
However, as also suggested earlier, rotating the MMI waveguide has the potential to greatly improve alignment tolerance.
Figure \ref{fig:Figure_angled} shows simulations of a device optimized for operation at an angle.
Figure \ref{fig:Figure_angled}(a) shows the field profile of the MIMMIC with a rotated MMI waveguide. 
This device has a MMI waveguide width of \qty{2.5}{\micro\meter} and an ON-state gap $g_{opt}(V_{oper})=$ \qty{130}{\nano\meter}.
The rotation is \qty{2.8}{\degree}.

Figure \ref{fig:Figure_angled}(b) shows the transmission to the drop- waveguide in the ON-state as a function of the MMI waveguide length.
Here, the center of the MMI waveguide is positioned perfectly in the middle between the two fixed waveguides.
Unlike with the MMI waveguide parallel to the fixed waveguides, there are no periodic self-images in the two fixed waveguides.  
For a MMI waveguide length $L_{MMI}>$\qty{100}{\micro\meter}, all light from the through-waveguide couples into the MMI waveguide and back into the drop-waveguide, similar to the non-rotated device.
However, for longer $L_{MMI}$, any lateral alignment will not change the geometry of the active part of the switch. 
The length increase only functions to improve the performance when there is a lateral misalignment $dy$, as demonstrated in Fig. \ref{fig:Figure_angled}(c). 
Transfer printing alignment tolerance can therefore be improved simply by increasing $L_{MMI}$. Consequently, the angled MIMMIC design offers a route to overcoming the performance reduction due to lateral misalignment observed in the first device iterations.

\section{Conclusion}

In conclusion, we designed an optical MEMS switch using a structure that combines directional coupling and multimode interference.
The MIMMIC switch was fabricated in \ce{Si3N4} and integrated onto a receptor substrate using transfer printing.
This hybrid integration approach eliminates the need for sacrificial layer etching on the receptor substrate, thereby alleviating associated process-compatibility constraints.
Optical insertion losses down to \qty{2.1}{dB} and extinction ratios up to \qty{15.5}{dB} were measured, with yield being primarily limited by transfer printing misalignment.
Beyond improving transfer printing accuracy, we showed how a MIMMIC switch can be designed to overcome transfer printing misalignment by rotating the MMI waveguide.
Combining hybrid integration with misalignment-tolerant optical design, the MIMMIC switch offers a promising route toward large-scale reconfigurable PICs in which MEMS switches can be integrated alongside process-sensitive components.

\begin{backmatter}

\bmsection{Acknowledgement}
The authors thank Tobias Martens and Sohrab Ashraf for their contributions to the development of experimental setups.
We gratefully acknowledge support from the joint research program “Modular quantum computers” by Fujitsu Limited and Delft University of Technology, co-funded by the Netherlands Enterprise Agency under project number PPS2007. 
C.E-H. and J.R. acknowledge funding from the Dutch Research Council (NWO) through grant 601.QT.00.

\end{backmatter}


\end{document}